\documentclass[11pt]{article}
\usepackage[margin=1in]{geometry}
\usepackage{graphicx}
\usepackage{lineno}
\usepackage{authblk}
\usepackage{amsmath}
\graphicspath{{figures/}}

\title { Self-heating monitoring in nanofiber via Brillouin scattering }

\author[1,*]{Simon Colombel}
\author[1]{Maxime Zerbib}
\author[2]{Sylvie Lebrun}
\author[1]{Kien Phan Huy} 
\author[1]{Jérôme Salvi}
\author[1]{Jean-Charles Beugnot}

\affil[1]{Université Marie et Louis Pasteur, CNRS, SUPMICROTECH, institut FEMTO-ST, 25000 Besançon, France}
\affil[2]{Universit\'{e} Paris-Saclay, Institut d’Optique Graduate School, CNRS, Laboratoire Charles Fabry, 91127, Palaiseau, France}

\affil[*]{Corresponding author: simon.colombel@femto-st.fr}
\begin{document}
\maketitle

\begin{abstract}
We quantify light-induced heating in tapered silica optical fibers using Brillouin scattering measurements to assess self-heating.
The absorption of light in a subwavelength optical waveguide increases the temperature.
For two nanofibers (NF) with a diameter of 950 nm (corresponding to a reduced optical effective area), continuous-wave (CW) laser excitation at 95 mW produces an estimated temperature increase of 1 K. By using Brillouin backscattering, we clearly observe the threshold at which the pump power induces an increase in temperature in the waveguide.
At a pump power of 1 W and an emission wavelength of 1550 nm, the measured temperature reaches 15 K, and the nanofiber length does not affect the self-heating threshold.
Furthermore, because light absorption depends on the laser wavelength and waveguide losses, the laser light-induced heat changes accordingly.
Light-induced heat is naturally present in all photonic devices, and this technique can help monitor it.
\end{abstract}


Tapered optical fibers, commonly referred to as optical nanofibers (NF), are versatile devices with applications in multiple domains of physics. In quantum optics, they are used to generate correlated photon pairs \cite{cui_generation_2013}, efficiently collect and interface with quantum emitters \cite{schell2017coupling}, and manipulate individual atoms in the evanescent field of the guided mode \cite{balykin_atom_2004}. NFs are increasingly used in biomedicine \cite{zhang2025} as minimally invasive probes for localized excitation and detection. Furthermore, in non linear optics, the strong transverse confinement of light and the resulting high intensities in NFs significantly enhance light-matter interaction, lowering the required power thresholds and enabling compact, fiber-integrated non linear devices \cite{xu_nonlinear_2017}. 
However, when a high-power laser is injected into a waveguide, a small portion of the light is absorbed, heating the waveguide and rising its temperature. For non linear optics applications requiring high-power lasers, such as light conversion, this is a significant limitation \cite{ballato_prospects_2024}. This can also be a problem in the fiber sensor domain, causing an uncontrolled temperature shift in the measurements \cite{jinno1992nonlinear}.
High optical power causes self-heating, and the nanofiber temperature increases, as Tong \textit{et al.} recently demonstrated with a microresonator \cite{zhang2023high}.
Light-induced heat is not limited to nanofibers and is present in many waveguides and configurations. For example, in Brillouin light spectroscopy, light-induced heat can complicate the evaluation of acoustic parameters \cite{taylor2021heterodyne}. Integrated photonics is also widely used for communication and all optical signal processing, but strong light confinement can induce self-heating and modify the material properties \cite{briant2022photonic}. 
Light-induced heating is generally observed in photothermal applications when the light wavelength corresponds to an absorption band of a gas \cite{zhao2026ultrasensitive}. 
Recently, a Brillouin frequency shift (BFS) of 2 MHz, attributed to laser-induced heating, was reported at a pump power of 29 dBm in a CO$_{2}$-filled hollow-core fiber with a large core diameter \cite{Xu2026}. 
Researchers have investigated self-heated nanofibers under both ambient pressure \cite{Lebrun2026} and vacuum conditions \cite{wuttke2013}. At a very low pressure below 10$^{-6}$ bar, the physics of light-induced heating is primarily governed by conduction. At ambient pressure, conduction and convection affect the thermodynamic equilibrium. The physics behind self-heating is based on two coupled parameters: $k$, which is an absorption coefficient linked to the surface roughness and the presence of pollutants, and $h$, the convective coefficient between the material and the environment in $\text{W/m}^2$ \cite{aoki2026}.
To determine this temperature, it is possible to use nonlinear effects, such as Raman or Brillouin scattering. Spontaneous Raman scattering in silica is very weak compared to other nonlinear effects and therefore requires an amplitude-distributed measurement to locate temperature variation along a NF. 
In standard telecom fibers, Brillouin scattering exhibits a single Lorentzian resonance at 10.86 GHz (at 1550 nm), whereas tapered silica fibers support multiple acoustic resonances between 5 and 10 GHz, arising from surface, shear, and compression elastic waves due to the reduced optical effective index. Because these acoustic resonances originate exclusively from the optical nanofiber, Brillouin frequency measurements enable direct temperature sensing of the NF, without distributed sensing along the fiber link in which it is embedded.

In this work, we experimentally investigate light-induced heat dynamics in a low-loss tapered silica optical fiber at ambient conditions (pressure and temperature) without gas-absorption effects. Using Brillouin scattering, we also observe, for the first time, a power threshold corresponding to the laser power at which thermodynamic equilibrium is no longer maintained.

\begin{figure}[ht!]
\centering
\includegraphics[width=0.7\linewidth, height=0.75\textheight, keepaspectratio]{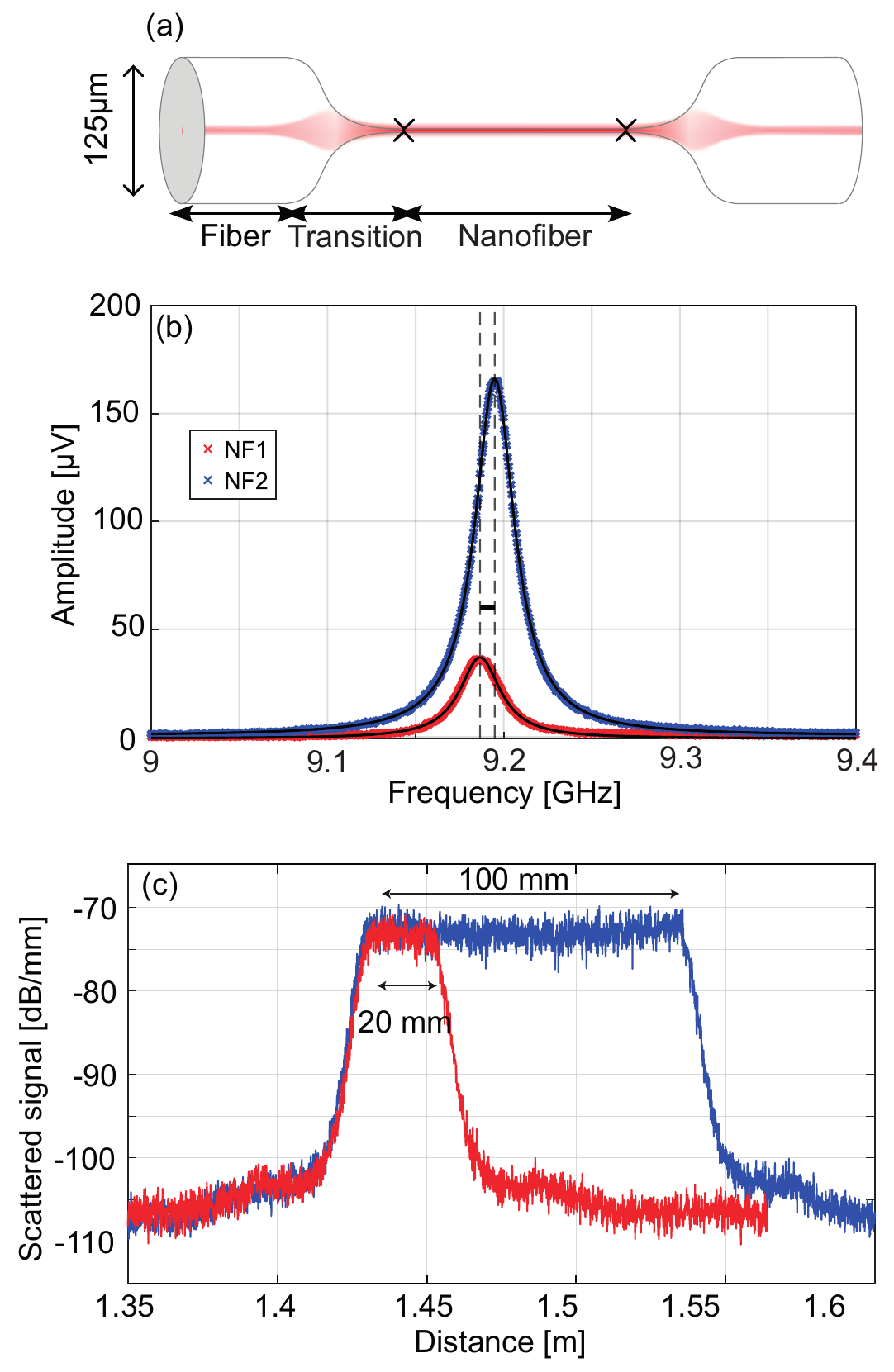}
\caption{(a) Schematic of an optical nanofiber.
(b) Experimental spontaneous Brillouin backscattering spectra of the two nanofibers at a pump power of 100 mW (Video bandwidth = 30 kHz, Resolution bandwidth = 300 kHz). The black curve represents the Lorentzian fit. The frequency difference between the L03 resonances (marked by the dotted line) is 8.3 MHz and corresponds to a diameter variation of 10 nm between the two nanofibers \cite{godet_brillouin_2017}.
(c) Experimental Rayleigh backscattering measurements with an OBR 4600 with a spectral range of 88 nm centered at a wavelength of 1566 nm, offering a spatial resolution of 10 $\mu$m for NF1 (20 mm) and NF2 (100 mm) in red and blue, respectively. For clarity, we add the nanofiber length.}
\label{ONF_Brillouin_LUNA}
\end{figure}

The nanofibers were fabricated using the heat-brush technique \cite{birks_shape_1992}. The preform was a standard SMF28 telecommunication single-mode fiber. The drawing setup consisted of two motorized translation stages, with the fiber clamped on each side of a fixed butane flame. 
The translation-stage control software enabled precise tailoring of the length, transverse dimension, and adiabaticity of the taper transitions, as well as accurate control of the nanofiber waist length and diameter. Two nominally identical diameters of tapered optical fibers have been used for this study, each with a 40 mm transition region and a 950 nm diameter NF and with variable waist length (see Fig. ~\ref{ONF_Brillouin_LUNA}(a)). Each transition section is specifically designed to satisfy the adiabaticity criterion. We designate NF1 as the nanofiber with a 20 mm waist length and NF2 as the nanofiber with a 100 mm waist length. The total insertion losses of the system were below 0.07 dB at a pump wavelength of 1550 nm, corresponding to an optical transmission of approximately 98\% through the nanofiber.
Figure \ref{ONF_Brillouin_LUNA}(b) presents the Brillouin spectra of the L03 resonance for the two nanofibers. We selected the L03 resonance for this study because it yields the most efficient Brillouin response \cite{zerbib2024stimulated}. We performed the Brillouin measurements, based on spontaneous heterodyne detection, immediately after fabricating the NF to experimentally determine the nanofibers' diameters \cite{godet_brillouin_2017}. NF1 and NF2 are separated by only 8 MHz, corresponding to a diameter difference of less than 10 nm. 
We believe that the nanofibers did not undergo any stress immediately after its manufacture. We performed the experiments directly on the fabrication bench, and we did not manipulate the nanofibers to avoid changing the strain. The initially measured Brillouin frequency resonance can then be used as a reference.  

The main sources of Rayleigh scattering in tapered fibers are refractive-index fluctuations in the silica glass \cite{hoffman2015rayleigh} and surface-roughness scattering in the taper waist region \cite{haddad2021microscopic}. Smaller nanofiber diameters lead to a smaller effective mode area and therefore to a more efficient collection of backscattered light until the mode begins to expand into the surrounding medium.
The two NFs were also characterized using Rayleigh measurements performed with a commercial OBR 4600. The scattered signal profile are depicted in figure \ref{ONF_Brillouin_LUNA}(c). It confirm that the transition shapes are similar and that the lengths of the fiber match the expected values. They also provide information on the surface characteristics of the fibers. The nanofibers' responses are flat, indicating that no dust or other contaminants have accumulated.  
In both measurements, NF1 and NF2 exhibit comparable Rayleigh scattering levels owing to their identical diameters \cite{lai2017fiber}. The Rayleigh scattering signal increases in the nanofiber because of the evanescent field and reduced optical effective area. The agreement between the symmetric taper profiles and the scattering traces confirmed the reproducibility and quality of the nanofiber fabrication system. Consequently, the only difference between the two samples is their length.
The experimental setup is based on the heterodyne Brillouin detection method presented in our previous work \cite{godet_brillouin_2017}. Since the Stokes and anti-Stokes components are equally efficient in the spontaneous regime, the signal measured in the electrical domain corresponds to their superposition. The total loss measurements corresponded to the difference between the transmitted and injected pump power. A 99/1 coupler placed before the NF enables precise measurement of optical injection loss.
Each part of the nanofiber can be viewed in the spectrum at different frequencies. Brillouin interaction in the nanofiber creates different resonances at different frequencies corresponding to different geometrical parts of the nanofiber. It is easy to find the resonance originating from the NF itself. The significant efficiency of Brillouin scattering in silica nanofibers, approximately 15 m$^{-1}$ W$^{-1}$ \cite{zerbib2024stimulated}, combined with very high transmission, enables the observation of spontaneous Brillouin scattering in a 20 mm long silica nanofiber with a pump power of only a few milliwatts. If the NF is not stretched, the Brillouin frequency shift is caused only by thermal changes. We used the same laser to heat the waveguide and measure the temperature variation, and we studied the effect of length on self-heating. 
 
\begin{figure}[ht!]
\centering
\includegraphics[width=0.7\linewidth, height=0.75\textheight, keepaspectratio]{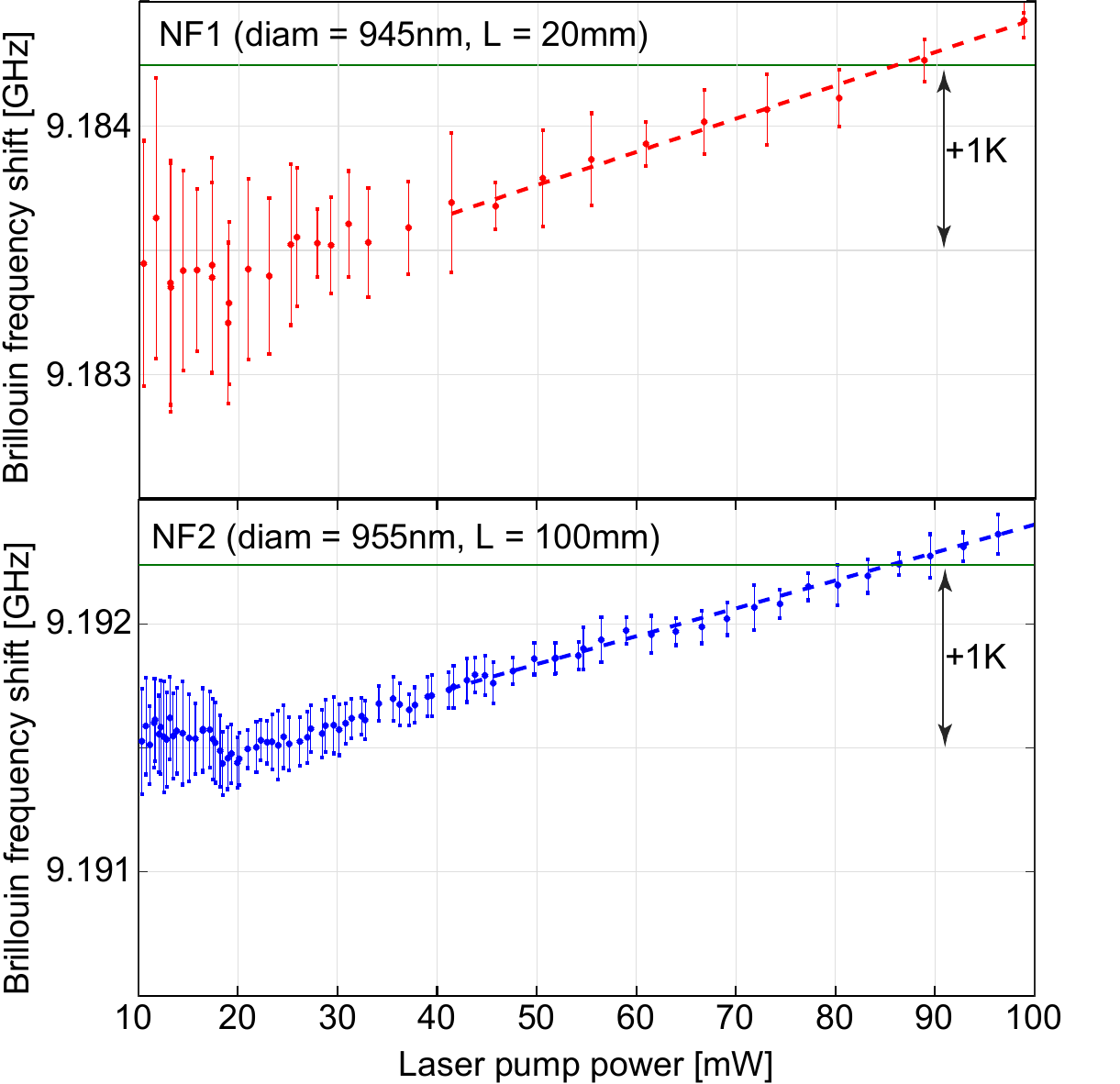}
\caption{Brillouin frequency shift in silica nanofiber as a function of pump power for NF1 and NF2, corresponding to different nanofiber lengths. The red and blue points correspond to the short and long NF, respectively. The red and blue dotted lines correspond to the linear fit for pump power above 40 mW. The linear coefficients for NF1 (short) and NF2 (long) are 13.4 MHz$/$W and 11.3 MHz$/$W, respectively. The green line represents a temperature increase of 1 K.}
\label{autoechauffement_fil_long_court_1°}
\end{figure}

Figure \ref{autoechauffement_fil_long_court_1°} shows the Brillouin frequency resonance for the two nanofibers as a function of the pump laser power. We performed a Lorentzian fit to extract the frequency resonance, and the error bar reflects the standard deviation of the frequency shift over six measurements. An increase in the Brillouin frequency as a function of pump power suggests a light-induced thermal effect. When the laser power is reduced, the Brillouin frequency returns to its initial value. No hysteresis effect is observed. Each data point corresponds to six successive measurements. The error bars, which reflect the statistical dispersion of the fitted Brillouin frequency shift, indicate that the interaction is stable over this time scale. In the absence of external perturbations, a steady thermal state is maintained, in equilibrium with the surrounding environment. For the two nanofibers with a diameter of 955 nm and 945 nm, the nanofiber temperature rises by 1 K at a pump power of 95 mW for a pump wavelenght of 1550 nm.

The thermal effects induced by light originate from two cumulative physical effects. In silica, a nonradiative relaxation process occurs, and part of the absorbed laser light is converted into heat, which increases the nanofiber temperature. The self-heating threshold depends directly on the optical power density (i.e., waveguide diameter), linear losses (i.e., part of optical power absorption), and the waveguide environment (i.e., thermal conductivity). For example, the self-heating effect is smaller when the nanofiber is placed in a vacuum \cite{aoki2026}. Temperature variations induced by light propagation in the tapered optical fiber modify both the refractive index and the speed of sound, thereby changing the Brillouin frequency. The temperature dependence of the refractive index is negligible compared with that of the speed of acoustic wave. Indeed, in optical fibers, the relationship between the BFS ($\nu_B$) and the longitudinal acoustic phonon velocity ($V_L$) is given by this linear relation : 
\begin{equation}
    \nu_B = \frac{2n_{eff} (T,\varepsilon) V_L (T,\varepsilon)}{\lambda_p},
\end{equation}

where $n_{eff}$ is the effective index of the optical mode. The temperature-induced variation in the refractive index is below $10^{-6}\ ^{\circ}\mathrm{C}$ \cite{hartog} and is negligible compared to the sensitivity of the acoustic wave. The extremely small diameter of the nanofibers decreases the force required for elongation. To suppress the strain contribution call $\varepsilon$, we did not strain the nanofibers during the experiment. 
The temperature coefficient of the Brillouin frequency shift can thus be derived as

\begin{equation}
    \theta = \frac{1}{\nu_B}\frac{d \nu_B}{dT} = \frac{1}{v_L}\frac{dv_L}{dT}.
    \label{eq:5}
\end{equation}

For silica glass, the temperature coefficient is equal to $9.2 \times 10^{-5}$~$^\circ$C$^{-1}$ \cite{carry2011temperature}.    
Using this parameter, we obtained a temperature coefficient of 0.844 MHz/$^\circ$C for an acoustic frequency of 9.183 GHz.
For pump powers below 30 mW, the Brillouin frequency is constant, indicating that the waveguide temperature is very close to the environment temperature. For pump power below 80 mW, the light-induced heating is below 1 K, and thermodynamic equilibrium is maintained for nanofibers with a diameter of 950 nm. We defined the self-heating threshold power as the pump laser power at which the waveguide temperature increase by 1 K, as a 1K sensitivity threshold is commonly used in the community \cite{hartog}. Moreover, the Brillouin frequency shift variation due to a 1 K temperature change is easily measurable. 
The light wavelength can affect the threshold because it changes the optical evanescent field, light confinement, and absorption. For pump powers above 30 mW, the Brillouin frequency shift increases linearly, with slopes of 13.4 and 11.3 MHz$/$W for short (20 mm) and long (100 mm) nanofibers, respectively. 
The thermal effect induced by light appears more important in short nanofibers because the conduction effect is smaller than in longer nanofibers \cite{Lebrun2026}. However, the temperature variations induced by light propagation in the two nanofibers were very similar, and both nanofibers showed a 1 K temperature increase at a pump power of 95 mW. Notably, the two samples had equivalent linear losses. 

\begin{figure}[ht]
\centering
\includegraphics[width=0.7\linewidth, height=0.75\textheight, keepaspectratio]{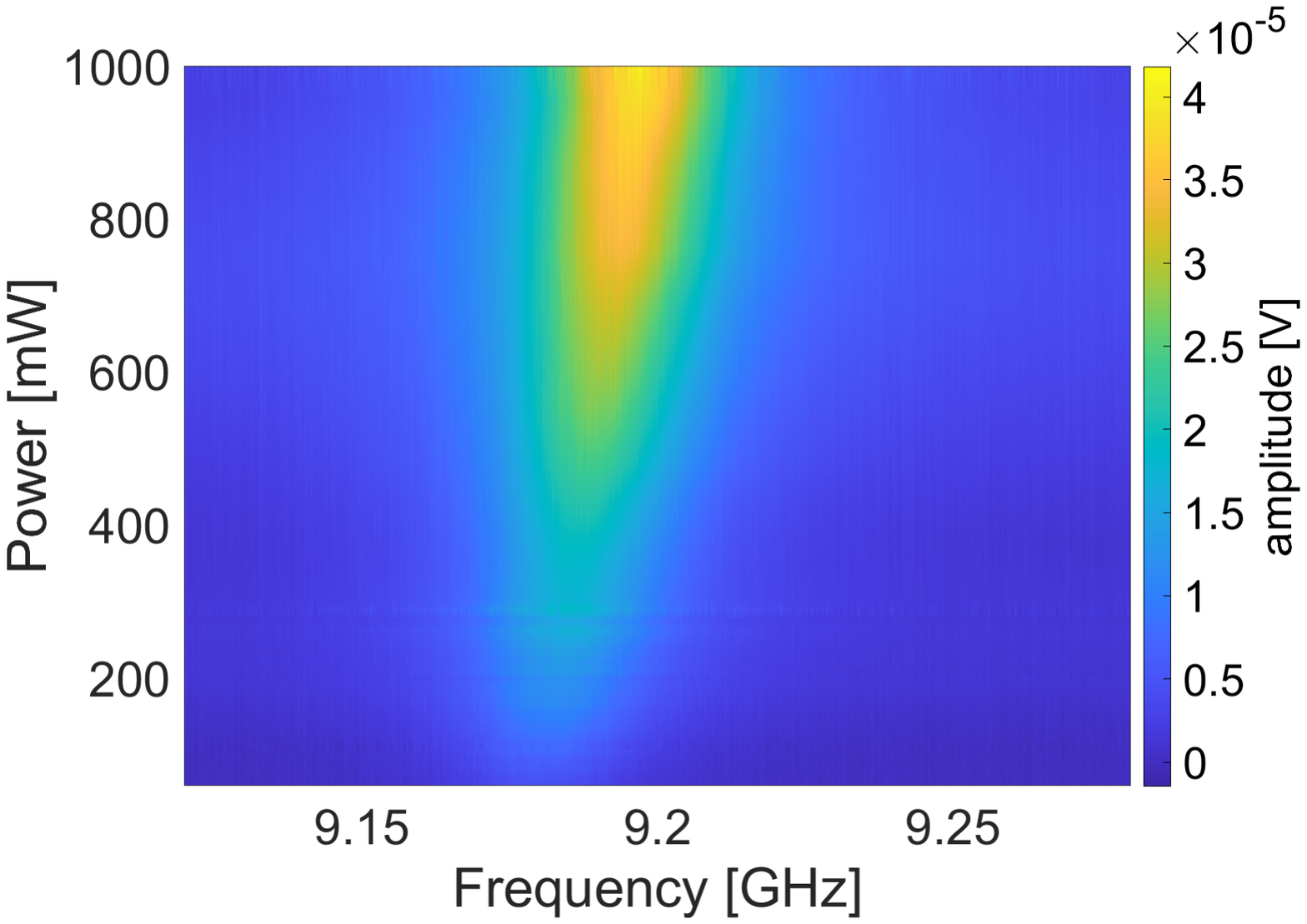}
\caption{Experimental Brillouin backscattering spectrum centered around L03 resonance at 9.18 GHz as a function of the incident pump power for the NF1 with a length of 20 mm.}
\label{waterfall_frequency}
\end{figure}

When temperature varies in a silica optical fiber, the amplitude, frequency, and linewidth of the Brillouin scattering process change. The amplitude of the Brillouin resonance is linked to the opto-acoustic efficiency and the material temperature. In our subwavelength-diameter waveguide configuration, it is very difficult to distinguish these effects and isolate the opto-acoustic interaction from light-induced heating. 
Figure \ref{waterfall_frequency} shows the Brillouin spectrum centered on the L03 resonance as a function of injected pump power. The Brillouin frequency shift and intensity increased with pump power. These two evolutions signify a variation of the temperature on the NF. An incident pump power of 1 W induced a Brillouin frequency of 9.194 GHz, corresponding to a frequency shift of 11.5 MHz and the temperature rise of 15 K. 

\begin{figure}[ht]
\centering
\includegraphics[width=0.7\linewidth, height=0.75\textheight, keepaspectratio]{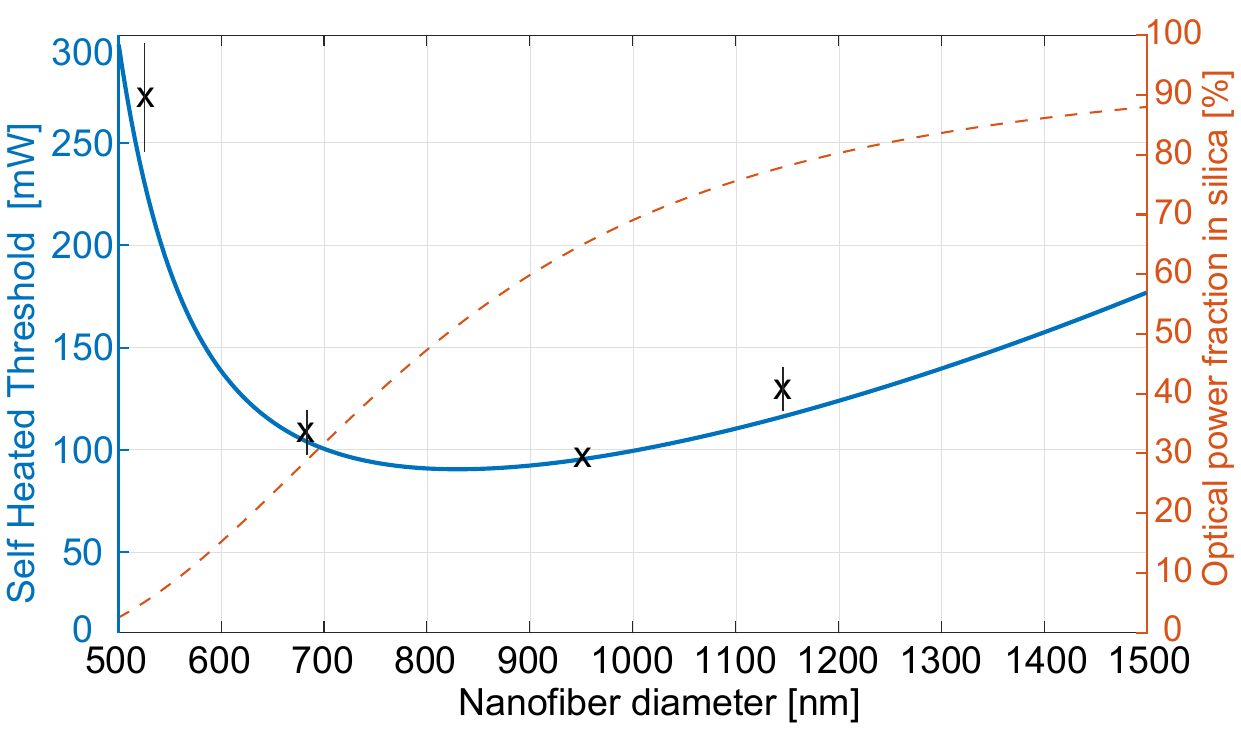}
\caption{Calculation of self-heated threshold and the optical power fraction on silica as a function of NF diameter. The optical power density is 9.2 MW/cm$^2$. The cross point represents the experimental measurement.}
\label{fig4}
\end{figure}

Figure \ref{fig4} shows the self-heating threshold as a function of the diameter of an air-clad nanofiber at a pump wavelength of 1550 nm. The theoretical threshold was estimated from experimental measurements: a power of 95 mW in a 950 nm diameter nanofiber corresponds to an optical intensity of 9.2 MW/cm$^2$ in the silica. This value was then used to estimate the threshold for other diameters. Measurements on samples with different diameters are also shown in the cross point on figure \ref{fig4}.

In this study, we investigated light-induced heat in a silica nanofiber. Using the Brillouin scattering method, which is a very efficient nonlinear effect in silica nanofibers, we demonstrate that a 1550 nm pump power of 95 mW increased the temperature of the 950 nm diameter nanofiber by 1 K. We defined the self-heating threshold as the pump laser power required to increase the waveguide temperature by 1 K, corresponding to the region where temperature rises linearly with pump power. Above this threshold, the nanofiber temperature increases by about 13 MHz per watt of CW pump power. Light absorption induces a slow thermal accumulation process that dynamically modifies both the Brillouin frequency shift and linewidth. In our case, the nanofiber diameter-to-pump-wavelength ratio is minimized, resulting in a high optical power density. Consequently, for other diameters, the self-heating power threshold increases with the square of the diameter. These results show that light-induced heating is possible at ambient temperature and pressure and at a pump wavelength where linear losses are minimal. These findings indicate that Brillouin scattering can be used to track light-induced heating in a waveguide. This phenomenon is expected to contribute to the realization of gas and environmental sensors that leverage the self-heating effect in optical nanofibers.\\




\bibliography{biblio}

@article{zhang2025,
  title={Materials and device strategies to enhance spatiotemporal resolution in bioelectronics},
  author={Zhang, Jing and Cheng, Zhe and Li, Pengju and Tian, Bozhi},
  journal={Nature Reviews Materials},
  volume={10},
  number={6},
  pages={425--448},
  year={2025},
  publisher={Nature Publishing Group UK London}
}

@article{aoki2026,
  title={Reduction of hydroxyl groups in optical nanofibers via in-fiber laser heating},
  author={Oguri, Koki and Harada, Ken-ichi and Ruddell, Samuel K and Webb, Karen E and Aoki, Takao},
  journal={arXiv preprint arXiv:2609.07465},
  year={2026}
}

@article{zhang2023high,
  title={High-power continuous-wave optical waveguiding in a silica micro/nanofibre},
  author={Zhang, Jianbin and Kang, Yi and Guo, Xin and Li, Yuhang and Liu, Keying and Xie, Yu and Wu, Hao and Cai, Dawei and Gong, Jue and Shi, Zhangxing and others},
  journal={Light: Science \& Applications},
  volume={12},
  number={1},
  pages={89},
  year={2023},
  publisher={Nature Publishing Group UK London}
}

@article{zerbib2024stimulated,
  title={Stimulated Brillouin scattering in silica optical nanofibers},
  author={Zerbib, Maxime and Deroh, Moise and Sylvestre, Thibaut and Huy, Kien Phan and Beugnot, Jean-Charles},
  journal={APL Photonics},
  volume={9},
  number={10},
  year={2024},
  publisher={AIP Publishing}
}

@article{carry2011temperature,
  title={Temperature coefficient of the high-frequency guided acoustic mode in a photonic crystal fiber},
  author={Carry, Emile and Beugnot, Jean-Charles and Stiller, Birgit and Lee, Min W and Maillotte, Herv{\'e} and Sylvestre, Thibaut},
  journal={Applied optics},
  volume={50},
  number={35},
  pages={6543--6547},
  year={2011},
  publisher={Optical Society of America}
}

@article{jinno1992nonlinear,
  title={Nonlinear Sagnac interferometer switch and its applications},
  author={Jinno, Masahiko and Matsumoto, Takao},
  journal={IEEE Journal of Quantum electronics},
  volume={28},
  number={4},
  pages={875--882},
  year={1992},
  publisher={IEEE}
}

@article{lai2017fiber,
  title={Fiber taper characterization by optical backscattering reflectometry},
  author={Lai, Yu-Hung and Yang, Ki Youl and Suh, Myoung-Gyun and Vahala, Kerry J},
  journal={Optics Express},
  volume={25},
  number={19},
  pages={22312--22327},
  year={2017},
  publisher={Optical Society of America}
}

@article{zhao2026ultrasensitive,
  title={Ultrasensitive Gas Detection via Polarization-Mode Photothermal Interferometry in a Single-Mode Nanofiber Coupler},
  author={Zhao, Pengcheng and Bao, Haihong and Ho, Hoi Lut and Zhao, Shuangxiang and Jin, Wei},
  journal={Nano Letters},
  year={2026},
  publisher={ACS Publications}
}

@article{godet_brillouin_2017,
  title={Brillouin spectroscopy of optical microfibers and nanofibers},
  author={Godet, Adrien and Ndao, Abdoulaye and Sylvestre, Thibaut and Pecheur, Vincent and Lebrun, Sylvie and Pauliat, Gilles and Beugnot, Jean-Charles and Phan Huy, Kien},
  journal={Optica},
  volume={4},
  number={10},
  pages={1232--1238},
  year={2017}
}

@article{schell2017coupling,
  title={Coupling quantum emitters in 2D materials with tapered fibers},
  author={Schell, Andreas W and Takashima, Hideaki and Tran, Toan Trong and Aharonovich, Igor and Takeuchi, Shigeki},
  journal={Acs Photonics},
  volume={4},
  number={4},
  pages={761--767},
  year={2017},
  publisher={ACS Publications}
}

@article{hoffman2015rayleigh,
  title={Rayleigh scattering in an optical nanofiber as a probe of higher-order mode propagation},
  author={Hoffman, Jonathan E and Fatemi, Fredrik K and Beadie, Guy and Rolston, Steven L and Orozco, Luis A},
  journal={Optica},
  volume={2},
  number={5},
  pages={416--423},
  year={2015},
  publisher={Optical Society of America}
}

@article{haddad2021microscopic,
  title={Microscopic imaging along tapered optical fibers by right-angle Rayleigh light scattering in linear and nonlinear regime},
  author={Haddad, Yosri and Chr{\'e}tien, Jacques and Beugnot, Jean-Charles and Godet, Adrien and Phan-Huy, Kien and Margueron, Samuel and Fanjoux, Gil},
  journal={Optics Express},
  volume={29},
  number={24},
  pages={39159--39172},
  year={2021},
  publisher={Optical Society of America}
}

@article{wuttke2013,
  title={Thermalization via Heat Radiation of an Individual Object Thinner than the Thermal Wavelength},
  author={Wuttke, C and Rauschenbeutel, A},
  journal={Physical Review Letters},
  volume={111},
  number={2},
  pages={024301},
  year={2013},
}

@article{birks_shape_1992,
	title = {The shape of fiber tapers},
	volume = {10},
    year = {1992},
	url = {http://ieeexplore.ieee.org/document/134196/},
	doi = {10.1109/50.134196},
	pages = {432--438},
	number = {4},
	journal = {J. Lightwave Technol.},
	author = {Birks, T.A. and Li, Y.W.}
}

@article{balykin_atom_2004,
  title={Atom trapping and guiding with a subwavelength diameter optical fiber},
  author={Balykin, VI and Hakuta, K and Le Kien, Fam and Liang, JQ and Morinaga, M},
  journal={Physical Review A},
  volume={70},
  number={1},
  pages={011401},
  year={2004}
}

@article{xu_nonlinear_2017,
  title={Nonlinear optics in optical-fiber nanowires and their applications},
  author={Xu, Fei and Wu, Zhen-xing and Lu, Yan-qing},
  journal={Progress in Quantum Electronics},
  volume={55},
  pages={35--51},
  year={2017}
}

@article{ballato_prospects_2024,
  title={Prospects and challenges for all-optical thermal management of fiber lasers},
  author={Ballato, John and Dragic, Peter D and Digonnet, Michel JF},
  journal={Journal of Physics D: Applied Physics},
  volume={57},
  number={16},
  pages={162001},
  year={2024}
}

@article{cui_generation_2013,
  title={Generation of correlated photon pairs in micro/nano-fibers},
  author={Cui, Liang and Li, Xiaoying and Guo, Cheng and Li, YH and Xu, ZY and Wang, LJ and Fang, Wei},
  journal={Optics letters},
  volume={38},
  number={23},
  pages={5063--5066},
  year={2013}
}

@article{taylor2021heterodyne,
  title={Heterodyne Brillouin microscopy for biomechanical imaging},
  author={Taylor, Michael A and Kijas, Amanda W and Wang, Zhao and Lauko, Jan and Rowan, Alan E},
  journal={Biomedical Optics Express},
  volume={12},
  number={10},
  pages={6259--6268},
  year={2021}
}

@book{hartog,
  title={An introduction to distributed optical fibre sensors},
  author={Hartog, Arthur H},
  year={2017},
  publisher={CRC press}
}

@article{briant2022photonic,
  title={Photonic and optomechanical thermometry},
  author={Briant, Tristan and Krenek, Stephan and Cupertino, Andrea and Loubar, Ferhat and Braive, R{\'e}my and Weituschat, Lukas and Ramos, Daniel and Martin, Maria Jose and Postigo, Pablo A and Casas, Alberto and others},
  journal={Optics},
  volume={3},
  number={2},
  pages={159--176},
  year={2022},
  publisher={MDPI}
}

@Article{Lebrun2026,
AUTHOR = {Jeunesse, Pierre and Abdedou, Yanis and Barlas, Mirza and Baudry, Aloïs and Lebrun, Sylvie},
TITLE = {Study of Laser Self-Heating Tapered Silica Microfibers in Air},
JOURNAL = {Photonics},
VOLUME = {13},
YEAR = {2026},
NUMBER = {8},
ARTICLE-NUMBER = {758},
URL = {https://www.mdpi.com/2304-6732/13/8/758},
ISSN = {2304-6732}
}

@article{Xu2026,
author = {Dahao Xu and Nuo Li and Caoyuan Wang and Wenzhe Xiao and Jie Zhu and Yu Qin and Yichun Shen and Limin Xiao},
journal = {Opt. Lett.},
number = {17},
pages = {4832--4835},
publisher = {Optica Publishing Group},
title = {Photothermal-induced Brillouin dynamics in CO2-filled anti-resonant hollow-core fibers},
volume = {51},
month = {Sep},
year = {2026},
url = {https://opg.optica.org/ol/abstract.cfm?URI=ol-51-17-4832},
doi = {10.1364/OL.611393}
}

\end{document}